\documentclass[11pt]{article}
\usepackage[letterpaper,hmargin=1in,vmargin=0.76in]{geometry}
\usepackage[T1]{fontenc}
\usepackage{lmodern,microtype,amsmath,amssymb,amsthm,tikz,xcolor}
\usepackage{cite}
\usepackage[colorlinks=true,linkcolor=blue!75!black,citecolor=green!45!black,urlcolor=blue!75!black]{hyperref}
\newtheorem{theorem}{Theorem}
\newtheorem{proposition}{Proposition}[section]
\newtheorem{exttheorem}{Theorem}

\newtheorem{claim}{Claim}
\theoremstyle{definition}
\newtheorem*{definition}{Definition}
\newcommand{\C}{\mathbb C}
\newcommand{\ket}[1]{\lvert #1\rangle}
\newcommand{\bra}[1]{\langle #1\rvert}
\newcommand{\swap}{\operatorname{SWAP}}
\definecolor{wire}{HTML}{235A70}
\title{Exponential lower bounds on exact stabilizer rank of magic states}
\author{Yinchen Liu\thanks{Tsinghua University. \href{mailto:liuyinch23@mails.tsinghua.edu.cn}{\texttt{liuyinch23@mails.tsinghua.edu.cn}}}
\and
Huanyi Zhou\thanks{Tsinghua University. \href{mailto:zhouhuan24@mails.tsinghua.edu.cn}{\texttt{zhouhuan24@mails.tsinghua.edu.cn}}}}
\date{December 1, 2026}
\begin{document}
\maketitle
\vspace{-1em}
\begin{abstract}
For the single-qubit magic state $\ket T=(\ket0+e^{i\pi/4}\ket1)/\sqrt2$, we prove that the minimum number of stabilizer states in an exact linear decomposition of $\ket T^{\otimes n}$ is at least $2^{n/384}$ for every $n\ge1$. The proof combines the tripartite stabilizer normal form with compatible spectral points from OpenAI's preprint on Euclidean geometry in the asymptotic spectrum of tensors. Using results on semidirect sums of tensors and rectangular matrix multiplication exponents that build on OpenAI's matrix-multiplication preprints, we improve this bound to $2^{0.0656n}>2^{n/16}$ for the exact stabilizer rank of any product $\bigotimes_{j=1}^n\ket{\psi_j}$ of pure non-stabilizer states.
\end{abstract}
\medskip
\noindent\textbf{AI disclosure.} The authors had previously considered using spectral points to lower-bound stabilizer rank. ChatGPT Astra 6.2 obtained the exponential lower bound in Theorem~\ref{thm:main} by applying results from OpenAI's November 24, 2026 preprint~\cite{OAI}. ChatGPT and Gemini 4 Neon also assisted with the bound in Appendix~\ref{app:pauli}, proof simplification, literature review, and writing. The authors have verified all arguments and citations in this paper and take full responsibility for its contents.

\section{Introduction}
The $n$-qubit state space $(\C^2)^{\otimes n}$ has computational basis $\{\ket{x}:x\in\{0,1\}^n\}$. For $b\in\{0,1\}$, define the single-qubit Pauli operators by $X\ket b=\ket{1-b}$, $Z\ket b=(-1)^b\ket b$, $Y=iXZ$, and $I\ket b=\ket b$. The $n$-qubit Pauli group consists of $n$-fold tensor products of these operators multiplied by phases in $\{\pm1,\pm i\}$. A \emph{Clifford unitary} on $n$ qubits is a unitary operator preserving this group under conjugation. Up to global phase, the Clifford group is generated by the Hadamard, phase ($\operatorname{diag}(1,i)$), and controlled-NOT (CNOT) gates~\cite{Got,AG}.
The \emph{stabilizer} of a pure $n$-qubit state (unit vector) $\ket{\psi}$ is the subgroup of Pauli operators $P$ satisfying $P\ket{\psi}=\ket{\psi}$.
The state $\ket{\psi}$ is a \emph{stabilizer state} if its stabilizer has order $2^n$, or equivalently if $\ket{\psi}=U\ket{0}^{\otimes n}$ for a Clifford unitary $U$~\cite[Thm.~1]{AG}.

Clifford gates, stabilizer-state preparations, and measurements of Hermitian Pauli operators are called \emph{stabilizer operations}. Circuits using these operations on stabilizer inputs can be simulated efficiently on a classical computer by the Gottesman--Knill theorem~\cite{Got,AG}. A pure state on finitely many qubits that is not a stabilizer state is called a \emph{magic state}. In the model of Bravyi and Kitaev~\cite{BK}, the standard magic state
\[
\ket T=\frac{\ket0+e^{i\pi/4}\ket1}{\sqrt2}
\]
is Bravyi and Kitaev's $H$-type state $\ket{A_0}$~\cite[\S~VI]{BK} and implements $T=\operatorname{diag}(1,e^{i\pi/4})$ by magic-state injection~\cite{ZLC,BK}. For a nonzero vector $\ket{\psi}$ on $n$ qubits, the \emph{exact stabilizer rank} $\chi(\ket{\psi})$ is the smallest $r$ such that
\[
\ket{\psi}=\sum_{i=1}^r c_i \ket{s_i},\qquad c_i\in\C,\quad \ket{s_i}\text{ stabilizer states on }n\text{ qubits}.
\]
Low-rank decompositions of magic states are used in classical simulation algorithms for circuits with relatively few non-Clifford gates~\cite{BSS,BG,BBCCGH}.

Bravyi, Smith, and Smolin~\cite[App.~C]{BSS} obtained an $\Omega(\sqrt n)$ lower bound on $\chi(\ket H^{\otimes n})$, where $\ket H$ is the Hadamard $+1$ eigenstate and is Clifford-equivalent to $\ket T$~\cite[App.~A.2]{PSV}. Peleg, Shpilka, and Volk~\cite[Thm.~1.1]{PSV} improved the bound to $\Omega(n)$. Labib~\cite[Thm.~1.1]{Lab} obtained an analogous bound for a family of generalized $T$ states in all prime dimensions via higher-order Fourier analysis. Lovitz and Steffan~\cite{LS} proved exponential lower bounds for certain products of nonidentical single-qubit states.

Mehraban and Tahmasbi~\cite[Thm.~1.1]{MT} proved a nearly quadratic lower bound on the approximate stabilizer rank of $\ket T^{\otimes n}$ at every fixed Euclidean error $0<\delta<1$. Sinha and Lovitz~\cite[Cor.~6.4]{SL} obtained an $\Omega(n^2/\log n)$ bound for tensor powers of any fixed single-qubit pure non-stabilizer state, including for the exact stabilizer rank ($\delta=0$). Pei~\cite{Pei} obtained an exponential lower bound on $\chi(\ket T^{\otimes n})$ assuming an exponential circuit-size lower bound for binary syndrome decoding. Qassim, Pashayan, and Gosset~\cite{QPG} bounded $\chi(\ket T^{\otimes n})$ from above by $O(2^{(\log_2 3)n/4})$. We use OpenAI's planar Euclidean spectral-point construction~\cite{OAI} (stated as Theorem~\ref{thm:oai} in Section~\ref{sec:proof}) to prove the exponential lower bound conjectured in~\cite[\S~II]{BSS} with an explicit constant in the exponent.

\begin{theorem}\label{thm:main}
Under Theorem~\ref{thm:oai} below~\cite[Thm.~1.1(1),(2)]{OAI}, for every integer $n\ge1$,
\[
\chi(\ket T^{\otimes n})\ge 2^{n/384}.
\]
\end{theorem}

Section~\ref{sec:proof} gives a short proof of Theorem~\ref{thm:main}. In Appendix~\ref{app:pauli}, we use recent results on semidirect sums of tensors~\cite{Li} and rectangular matrix multiplication exponents~\cite{VW} to strengthen and generalize Theorem~\ref{thm:main} (Proposition~\ref{prop:pauli}) to $\chi\bigl(\bigotimes_{j=1}^n\ket{\psi_j}\bigr)\ge 2^{0.0656n}>2^{n/16}$ for any product of pure non-stabilizer states $\ket{\psi_1},\dots,\ket{\psi_n}$.

\paragraph{Concurrent work.} Ryan~\cite{Ryan} uses OpenAI's spectral-point theorem~\cite{OAI} (Theorem~\ref{thm:oai}) to obtain an exponential exact stabilizer rank lower bound for tensor powers of any fixed pure non-stabilizer state and formalizes this implication in Lean~4 with Theorem~\ref{thm:oai} as an input. His lower bound on the exponent for $\ket T^{\otimes n}$ depends on the size of a witness whose existence he proves. In the qutrit setting, improving on the $\Omega(m/\log m)$ exact stabilizer rank lower bounds of Labib and Russo~\cite{LR} for $m$ copies of states in the Hadamard-eigenstate and Norrell orbits, Gemini~4 Hydrogen and Rajvardhan~\cite{Rajvardhan} (building on an earlier version of our work) report exponential lower bounds for the Strange, Norrell, Hadamard-eigenstate, and qutrit $T$-state Clifford orbits, assuming Euclidean tensor prices and Zariski density of the corresponding postselected circuits.

\section{Proof of Theorem~\ref{thm:main}}\label{sec:proof}
We use Strassen's asymptotic spectrum of tensors~\cite{Strassen}, whose connection to multipartite quantum entanglement was developed in~\cite{CVZ}. Let $S$ be a finite set of at least two parties. A tensor on $S$ is a vector in $\bigotimes_{x\in S} V_x$, where the $V_x$ are finite-dimensional complex vector spaces. Given tensors $U\in\bigotimes_x V_x$ and $V\in\bigotimes_x W_x$, their direct sum $U\oplus V$ is obtained by embedding the two tensors in disjoint blocks of $\bigotimes_x(V_x\oplus W_x)$ and adding them. Their tensor product $U\otimes V$ is grouped as an element of $\bigotimes_x(V_x\otimes W_x)$. We call $U$ a \emph{restriction} of $V$ if $U=(\bigotimes_x L_x)V$ for linear maps $L_x:W_x\to V_x$. In the following, we use plain letters $U,V$ for general tensors and ket notation $\ket{\cdot}$ for quantum states (viewed as tensors).

We next define spectral points. Intuitively, each spectral point is a potential function on tensors.
\begin{definition}[Spectral point]
A spectral point on $S$ is a nonnegative real-valued function $\phi$ on tensors on $S$ satisfying $\phi(U)\le\phi(V)$ whenever $U$ is a restriction of $V$, together with
\[
\phi(0)=0,\qquad \phi(1)=1,\qquad \phi(U\oplus V)=\phi(U)+\phi(V),\qquad \phi(U\otimes V)=\phi(U)\phi(V),
\]
where $1$ is the unit scalar tensor in $\bigotimes_{x\in S}\C$.
\end{definition}
In particular, $\phi$ is invariant under nonzero scaling and invertible local linear maps, and has value $1$ on every nonzero product of local vectors. Since an ordinary sum is a restriction of a direct sum, $\phi(U+V)\le\phi(U)+\phi(V)$ for tensors in the same space.

We now show that proving the exponential lower bound on $\chi(\ket T^{\otimes n})$ reduces to constructing a spectral point $\phi$ satisfying certain pairwise constraints, together with a witness state $\ket{\Psi}$ that can be prepared from copies of $\ket T$ using stabilizer operations with postselection and has a sufficiently large value of $\phi(\ket{\Psi})$. Intuitively, this reduction relies on the tripartite stabilizer normal form of Bravyi, Fattal, and Gottesman~\cite{BFG}.

\paragraph{The stabilizer rank bound.}
Fix three parties $\{A,B,C\}$. For nonnegative integers $a,b,c$, write $V_{a,b,c}=\C^{2^a}\otimes\C^{2^b}\otimes\C^{2^c}$, carrying $a,b,c$ qubits at $A,B,C$, respectively. For distinct parties $x,y\in\{A,B,C\}$, write $\ket{E_{xy}}=\ket{00}+\ket{11}$ for the Einstein--Podolsky--Rosen (EPR) state on $x,y$ (with $\C^1$ at the remaining party), and write $\ket{G}=\ket{000}+\ket{111}\in V_{1,1,1}$ for the three-party Greenberger--Horne--Zeilinger (GHZ) state on $A,B,C$.

Suppose $\phi$ is a spectral point on $\{A,B,C\}$ satisfying
\begin{equation}\label{eq:epr}
\phi(\ket{E_{AB}}),\,\phi(\ket{E_{BC}}),\,\phi(\ket{E_{CA}})\le 2^{2/3}.
\end{equation}
Since $\ket{G}=\ket{000}+\ket{111}$ is the direct sum $1\oplus 1$ of two scalar tensors, additivity gives $\phi(\ket{G})=2$. By the tripartite stabilizer normal form~\cite[\S~VI, Thm.~5]{BFG}, every stabilizer state $\ket{s}\in V_{a,b,c}$ is equivalent, under local Clifford unitaries on $A,B,C$ and up to a nonzero scalar, to a tensor product of $e$ pairwise EPR states among $\{A,B,C\}$, $g$ copies of $\ket{G}$, and local stabilizer states, with $2e+3g\le a+b+c$. By~\eqref{eq:epr}, scale invariance, and multiplicativity,
\[
\phi(\ket{s})\le (2^{2/3})^e\phi(\ket{G})^g = 2^{2e/3+g}\le 2^{(a+b+c)/3}.
\]
Now let $0\ne\ket{\psi}\in V_{a,b,c}$ and write a minimal stabilizer decomposition $\ket{\psi}=\sum_{i=1}^r c_i\ket{s_i}$ with $r=\chi(\ket{\psi})$, $c_i\ne 0$, and stabilizer states $\ket{s_i}\in V_{a,b,c}$. By subadditivity and invariance under nonzero scaling,
\begin{equation}\label{eq:rank}
\phi(\ket{\psi})\le\sum_{i=1}^r \phi(c_i\ket{s_i})=\sum_{i=1}^r \phi(\ket{s_i})\le r\,2^{(a+b+c)/3}
\quad\Longrightarrow\quad
\chi(\ket{\psi})\ge 2^{-(a+b+c)/3}\,\phi(\ket{\psi}).
\end{equation}

\paragraph{From a witness to $T$ states.}
By~\eqref{eq:rank} and multiplicativity of $\phi$, any state $\ket{\Psi}\in V_{a,b,c}$ with $2^{-(a+b+c)/3}\phi(\ket{\Psi})>1$ satisfies $\chi(\ket{\Psi}^{\otimes n})\ge (2^{-(a+b+c)/3}\phi(\ket{\Psi}))^n$, so its stabilizer rank grows exponentially under tensor powers. If $\ket{\Psi}$ can be prepared from finitely many copies of $\ket T$ using stabilizer operations with postselection, this lower bound transfers to tensor powers of $\ket T$. Theorem~\ref{thm:main} therefore reduces to the following claim. For completeness, we include the derivation here.

\begin{claim}\label{clm:gap}
Under Theorem~\ref{thm:oai} below, there exist a state $\ket{\Psi}\in V_{a,b,c}$ for some nonnegative integers $a,b,c$, an integer $t\ge1$, and a three-party spectral point $\phi$ satisfying~\eqref{eq:epr} such that
\[
\frac{\phi(\ket{\Psi})}{2^{(a+b+c)/3}}\ge 2^{t/384},
\]
and $\ket{\Psi}$ can be exactly prepared from $t$ copies of $\ket T$ using stabilizer operations with postselection.
\end{claim}

\begin{proof}[Proof of Theorem~\ref{thm:main} assuming Claim~\ref{clm:gap}]
Stabilizer operations with postselection map each stabilizer state to a scalar multiple of a stabilizer state or to zero~\cite{AG}, so this preparation cannot increase exact stabilizer rank. Repeating it $n$ times, using submultiplicativity of $\chi$ and applying~\eqref{eq:rank} with multiplicativity of $\phi$, gives
\[
\chi(\ket T^{\otimes n})^t\ge\chi(\ket T^{\otimes tn})
\ge\chi(\ket{\Psi}^{\otimes n})\ge (2^{-(a+b+c)/3}\phi(\ket{\Psi}))^n\ge 2^{nt/384}.
\]
Taking $t$-th roots proves the theorem.
\end{proof}

\paragraph{Spectral points and distances.}
For a spectral point $\phi$ on any finite set $S$ of at least two parties, define the \emph{spectral distance} $d_\phi(x,y)=\log_2\phi(\ket{E_{xy}})\in [0,1]$ for distinct $x,y\in S$ (where $\ket{E_{xy}}$ is as above, with $\C^1$ on $S\setminus\{x,y\}$), and $d_\phi(x,x)=0$. Then $d_\phi$ is a pseudometric (distinct parties may have distance zero). Indeed, $d_\phi(x,y)\ge 0$ by restriction to a product vector, $d_\phi(x,y)\le 1$ by subadditivity ($\phi(\ket{E_{xy}})\le\phi(\ket{00})+\phi(\ket{11})=2$), and $d_\phi$ is symmetric and satisfies the triangle inequality because $\ket{E_{xz}}$ is a restriction of $\ket{E_{xy}}\otimes\ket{E_{yz}}$ via the functional $\ket i\ket j\mapsto\mathbf{1}_{i=j}$ at $y$. Recently, OpenAI~\cite{OAI} proved a converse for planar Euclidean distances:

\smallskip
\begingroup
\setlength{\fboxsep}{6pt}
\setlength{\fboxrule}{0.6pt}
\noindent\fcolorbox{wire!45}{white}{%
\begin{minipage}{\dimexpr\linewidth-2\fboxsep-2\fboxrule\relax}
\setlength{\topsep}{0pt}
\setlength{\abovedisplayskip}{4pt plus 1pt minus 1pt}
\setlength{\belowdisplayskip}{4pt plus 1pt minus 1pt}
\begin{exttheorem}[Planar Euclidean spectral points, {\cite[Thm.~1.1(1),(2)]{OAI}}]\label{thm:oai}
\leavevmode\\
For each finite noncollinear set $J\subset\mathbb R^2$, let $W(J)$ be the half-perimeter of its convex hull. There exist spectral points $\phi_J$ on $J$ that satisfy
\[
W(J)\,d_{\phi_J}(x,y)=\|x-y\|_2 \qquad(x,y\in J)
\]
and are compatible: for noncollinear $I\subset J$ and any tensor $U$ on $I$ (with $\C^1$ on $J\setminus I$),
\[
\phi_I(U)^{W(I)}=\phi_J(U)^{W(J)}.
\]
\end{exttheorem}
\end{minipage}%
}\par
\endgroup
\begin{proof}[Proof of Claim~\ref{clm:gap}]
Let $A=A_0A_1$ and $C=C_1C_2$, where $A_0$ is a control qubit and $A_1,B,C_1,C_2$ are $k$-qubit registers for $k\ge1$. Starting from $\ket{+}_{A_0}$ and $k$ EPR pairs across each of $A_1C_1$ and $BC_2$, applying $\swap$ of $A_1$ and $B$ controlled on $A_0$ prepares the normalized witness $\ket{\Psi_k}\in V_{k+1,k,2k}$:
\begin{equation}\label{eq:psi}
\frac{1}{2^k}\ket{+}_{A_0}\ket{E_{A_1C_1}}^{\otimes k}\ket{E_{BC_2}}^{\otimes k}
\xrightarrow{\;\operatorname{c-SWAP}\;}
\ket{\Psi_k}=\frac{1}{2^k\sqrt2}\sum_{x,y\in\{0,1\}^k}
\bigl(\ket{0,x}_A\ket y_B+\ket{1,y}_A\ket x_B\bigr)\ket{x,y}_C .
\end{equation}
We first prove that $\ket{\Psi_k}$ can be prepared from $t=4k$ copies of $\ket T$ using stabilizer operations with postselection. Indeed, the initial state in~\eqref{eq:psi} is a stabilizer state, and each of the $k$ controlled bit swaps uses two CNOTs and one Toffoli. Jones's exact measurement-assisted Toffoli~\cite[Fig.~1(b)]{Jon} uses four $\{T,T^\dagger\}$ gates and stabilizer operations (postselecting on outcome~$0$ avoids the conditional $\mathrm{CZ}$). To inject one such gate~\cite{ZLC,BK}, apply a CNOT from its data qubit $d$ to a fresh ancilla $m$ in $\ket T$. Writing $\omega=e^{i\pi/4}$, its action is
\[
\operatorname{CNOT}_{d\to m}\bigl(\ket{\psi}_d\ket T_m\bigr)
=\frac{(T\ket{\psi})_d\ket0_m+\omega(T^\dagger\ket{\psi})_d\ket1_m}{\sqrt2}.
\]
Measuring $m$ in the computational basis and postselecting on $0$ or $1$ therefore applies $T$ or $T^\dagger$, respectively, up to global phase. This uses one copy of $\ket T$ per gate and hence $4k$ copies in total.

Now place two copies of $\ket{\Psi_k}$ on the unit equilateral triangles $ABC$ and $A'B'C$ in Figure~\ref{fig:equilateral}, sharing $C$ with $A',B'$ obtained by reflecting $A,B$ across $C$, and let $J=\{A,B,A',B',C\}$ (half-perimeter $W=1+\sqrt3$). Each triangle has half-perimeter $3/2$, so its spectral point satisfies~\eqref{eq:epr}.

Next, apply to $\ket{\Psi_k}_{ABC}\otimes\ket{\Psi_k}_{A'B'C}$ the local functional $\ket z\ket{z'}\mapsto\mathbf{1}_{z=z'}$ at party $C$. Under the correspondence $\ket u_{AB}\ket v_{A'B'}\leftrightarrow\ket u\bra v$, since~\eqref{eq:psi} has real amplitudes, this contraction yields the reduced state
\begin{equation*}
\rho=\operatorname{Tr}_C(\ket{\Psi_k}\bra{\Psi_k}) =\frac{1}{2^{2k+1}}\bigl(I_{A_0}\otimes I_{A_1B} + X_{A_0}\otimes\swap_{A_1,B}\bigr).
\end{equation*}
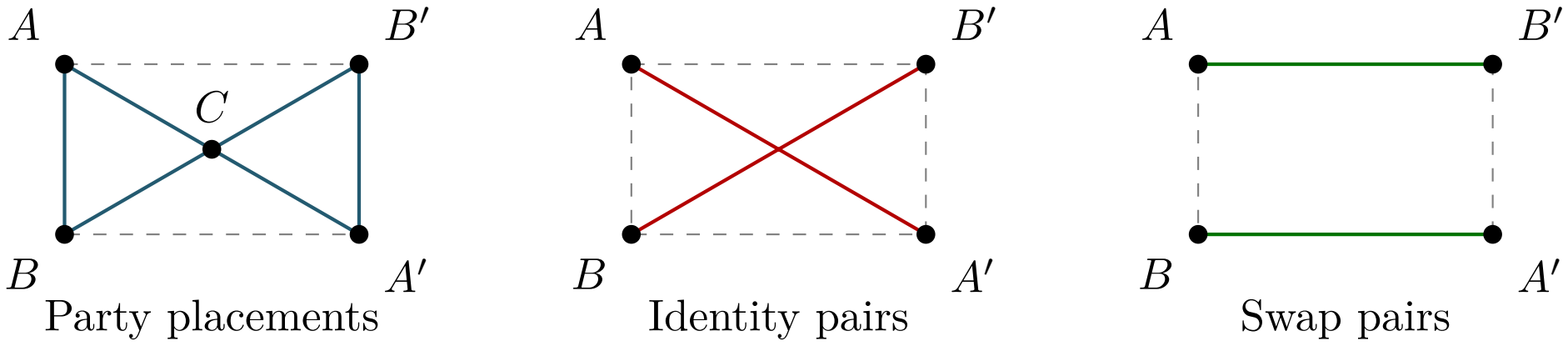
\begin{figure}[!htb]
\centering
\begin{tikzpicture}[font=\small,point/.style={circle,fill=black,inner sep=1.5pt}]
\foreach \offset/\panel in {0/0,4.5/1,9.0/2}{
  \begin{scope}[xshift=\offset cm]
    \coordinate (a) at (150:1.35); \coordinate (b) at (210:1.35);
    \coordinate (ap) at (330:1.35); \coordinate (bp) at (30:1.35);
    \coordinate (c) at (0,0);
    \draw[gray,dashed] (a)--(bp)--(ap)--(b)--cycle;
    \ifcase\panel
      \draw[wire,thick] (a)--(b)--(c)--cycle (ap)--(bp)--(c)--cycle;
      \node[point,label=above:$C$] at (c) {};
      \node at (0,-1.35) {Party placements};
    \or
      \draw[red!70!black,thick] (a)--(ap) (b)--(bp);
      \node at (0,-1.35) {Identity pairs};
    \or
      \draw[green!45!black,thick] (a)--(bp) (b)--(ap);
      \node at (0,-1.35) {Swap pairs};
    \fi
    \node[point,label=above left:$A$] at (a) {};
    \node[point,label=below left:$B$] at (b) {};
    \node[point,label=below right:$A'$] at (ap) {};
    \node[point,label=above right:$B'$] at (bp) {};
  \end{scope}
}
\end{tikzpicture}
\caption{Placement of two copies of $\ket{\Psi_k}$ on unit equilateral triangles $ABC$ and $A'B'C$ reflected across $C$, and the resulting EPR pairs on the data registers: diagonals $AA',BB'$ of length $2$ in $I_{A_0}\otimes I_{A_1B}$, and sides $AB',BA'$ of length $\sqrt3$ in $X_{A_0}\otimes\swap_{A_1,B}$ (the control pair lies on $AA'$ in both terms).}\label{fig:equilateral}
\end{figure}

Under this correspondence, $I_{A_0}\otimes I_{A_1B}$ is a product of $2k+1$ EPR pairs along the diagonals $AA'$ and $BB'$ of length $2$ in Figure~\ref{fig:equilateral}, so $\phi_J(I_{A_0}\otimes I_{A_1B})=2^{(4k+2)/W}$. Up to the local unitary $X$ on $A_0$, the second term $X_{A_0}\otimes\swap_{A_1,B}$ is a product of one EPR pair on $AA'$ (length $2$) and $2k$ EPR pairs on the sides $AB'$ and $BA'$ (length $\sqrt3$), so $\phi_J(X_{A_0}\otimes\swap_{A_1,B})=2^{-2k(2-\sqrt3)/W} \cdot 2^{(4k+2)/W}$. By scale invariance and subadditivity,
\[
\phi_J(\rho)\ge (1-2^{-2k(2-\sqrt3)/W})\,2^{(4k+2)/W}.
\]
By multiplicativity and monotonicity under restrictions, $\phi_J(\ket{\Psi_k}_{ABC})\,\phi_J(\ket{\Psi_k}_{A'B'C})\ge\phi_J(\rho)$. Choose the triangle with the larger value of $\phi_J$ and call its sites $A,B,C$. Then $\phi_J(\ket{\Psi_k}_{ABC})\ge\phi_J(\rho)^{1/2}$. Letting $\phi=\phi_{\{A,B,C\}}$, compatibility in Theorem~\ref{thm:oai} gives $\phi(\ket{\Psi_k})=\phi_J(\ket{\Psi_k}_{ABC})^{2W/3}\ge\phi_J(\rho)^{W/3}\ge (1-2^{-2k(2-\sqrt3)/W})^{W/3}\,2^{(4k+2)/3}$, and hence
\[
\log_2\frac{\phi(\ket{\Psi_k})}{2^{(4k+1)/3}}
\ge\frac{1+W\log_2(1-2^{-2k(2-\sqrt3)/W})}{3}.
\]
For $k=16$, the right-hand side is $0.17495\ldots>1/6=t/384$, since $t=4k=64$.
\end{proof}

\section*{Acknowledgments}
We thank Zhengyi Han and Hexuan Li for helpful discussions and encouragement.

\appendix
\section{A stronger bound for arbitrary products}\label{app:pauli}

\paragraph{EPR pairs and matrix multiplication.}
For integers $p,q,r\ge0$, the matrix multiplication tensor $\langle 2^p,2^q,2^r\rangle\in V_{p+q,q+r,r+p}$ is
\[
\langle 2^p,2^q,2^r\rangle
=\sum_{i\in\{0,1\}^p,\,j\in\{0,1\}^q,\,k\in\{0,1\}^r}\ket{i,j}_A\ket{j,k}_B\ket{k,i}_C
=\ket{E_{CA}}^{\otimes p}\otimes\ket{E_{AB}}^{\otimes q}\otimes\ket{E_{BC}}^{\otimes r}
\]
up to reordering qubits at each party.

Let $R(U)$ be the \emph{tensor rank} of $U$ (the minimum number of product tensors $u_A\otimes u_B\otimes u_C$ summing to $U$) and $\underline{R}(U)=\lim_{k\to\infty}R(U^{\otimes k})^{1/k}$ its asymptotic rank. For real $u,v,w\ge0$, the rectangular matrix multiplication exponent $\omega_{\C}(u,v,w)$ is the infimum of $\tau$ with $R(\langle 2^{\lceil ku\rceil},2^{\lceil kv\rceil},2^{\lceil kw\rceil}\rangle)=O(2^{k\tau})$ as $k\to\infty$ (we only use power-of-two sizes here because rounding matrix dimensions up to powers of two changes $R$ by at most a constant factor). In particular, $\omega_{\C}(p,q,r)=\log_2\underline{R}(\langle 2^p,2^q,2^r\rangle)$ for integers $p,q,r\ge0$.

For a spectral point $\phi$ on $\{A,B,C\}$ as in Section~\ref{sec:proof}, set $t_A=d_\phi(B,C)$, $t_B=d_\phi(C,A)$, and $t_C=d_\phi(A,B)$ in $[0,1]$. By Strassen's duality $\underline{R}(U)=\max_\phi\phi(U)$~\cite{Strassen}, multiplicativity, and permuting $\{A,B,C\}$, for integers $p,q,r\ge0$,
\[
\omega_{\C}(p,q,r)
=\max_\phi\log_2\phi(\langle 2^p,2^q,2^r\rangle)
=\max_\phi(p\,t_B+q\,t_C+r\,t_A)
=\max_\phi(p\,t_A+q\,t_B+r\,t_C).
\]
By homogeneity and continuity, this extends to all real $u,v,w\ge0$~\cite[\S~2]{VW}:
\begin{equation}\label{eq:omega-dual}
\omega_{\C}(u,v,w)=\max_\phi(u\,t_A+v\,t_B+w\,t_C).
\end{equation}
We call $U$ a \emph{degeneration} of $V$ if there exist an integer $e\ge0$ and local linear maps $L_x(\varepsilon)$ whose entries are polynomials in $\varepsilon$ such that $(\bigotimes_x L_x(\varepsilon))V=\varepsilon^e U+O(\varepsilon^{e+1})$. The axioms in Section~\ref{sec:proof} imply $\phi(U)\le\phi(V)$~\cite{Strassen,CVZ}: interpolating $\bigl((\bigotimes_x L_x(\varepsilon))V\bigr)^{\otimes k}$ (a degree-$O(k)$ polynomial in $\varepsilon$) expresses its $\varepsilon^{ke}$-coefficient $U^{\otimes k}$ as a linear combination of $O(k)$ restrictions of $V^{\otimes k}$, so $\phi(U)^k\le O(k)\,\phi(V)^k$ and $\phi(U)\le\phi(V)$ as $k\to\infty$.

We use two recent results building on OpenAI's preprints~\cite{OAI94,OAI94lb}:

\smallskip
\begingroup
\setlength{\fboxsep}{6pt}
\setlength{\fboxrule}{0.6pt}
\noindent\fcolorbox{wire!45}{white}{%
\begin{minipage}{\dimexpr\linewidth-2\fboxsep-2\fboxrule\relax}
\setlength{\topsep}{0pt}
\setlength{\abovedisplayskip}{4pt plus 1pt minus 1pt}
\setlength{\belowdisplayskip}{4pt plus 1pt minus 1pt}
\begin{exttheorem}[Semidirect-sum inequality, {\cite[Thm.~2.8]{Li}}]\label{thm:li}
\leavevmode\\
If tensors $U,V\in V_A\otimes V_B\otimes V_C$ have disjoint supports on both $B$ and $C$ (supported on subspaces with trivial intersection on $B$ and $C$), then every spectral point $\phi$ with $t_A>0$ satisfies
\[
\phi(U+V)^{1/t_A}\ge\phi(U)^{1/t_A}+\phi(V)^{1/t_A}.
\]
\end{exttheorem}
\medskip
\begin{exttheorem}[Rectangular matrix multiplication exponent, {\cite[Cor.~2]{VW}}]\label{thm:vw}
\leavevmode\\
For every $t\in[1/2,1]$,
\[
\omega_{\C}(1,t,1)=1+t+\frac{1}{4t}.
\]
\end{exttheorem}
\end{minipage}%
}\par
\endgroup
\smallskip

\begin{proposition}\label{prop:pauli}
Let $a=\log_2(4/3)$. Under Theorem~\ref{thm:li}, for every integer $n\ge1$ and any pure non-stabilizer states $\ket{\psi_1},\dots,\ket{\psi_n}$, each on finitely many qubits,
\[
\frac{1}{n}\log_2\chi\biggl(\bigotimes_{j=1}^n\ket{\psi_j}\biggr)
\ge \omega_{\C}(a,1/2,1/2)-1.
\]
Under Theorem~\ref{thm:vw}, the right-hand side equals $a-\frac12+\frac{1}{16a}=0.065626\ldots>1/{16}$.
\end{proposition}

\begin{proof}
By~\cite[App.~B]{Reichardt}, stabilizer operations with postselection reduce each $\ket{\psi_j}$ to a single-qubit pure non-stabilizer state without increasing $\chi\bigl(\bigotimes_{j=1}^n\ket{\psi_j}\bigr)$ (Section~\ref{sec:proof}), so assume each is on one qubit.

Set $(P_0,P_1,P_2)=(I,X,Z)$ and $P_g=P_{g_1}\otimes\cdots\otimes P_{g_n}$ for $g\in\{0,1,2\}^n$. With orthonormal basis $\{\ket0,\ket1,\ket2\}$ of $\C^3$, define $\mathcal L_n:(\C^2)^{\otimes n}\to(\C^2)^{\otimes n}\otimes(\C^3)^{\otimes n}\otimes(\C^3)^{\otimes n}$ on $\{A,B,C\}$ by
\[
\mathcal L_n(\ket\psi)=\sum_{g\in\{0,1,2\}^n}(P_g\ket\psi)_A\ket g_B\ket g_C,
\]
so $\mathcal L_n\bigl(\bigotimes_{j=1}^n\ket{\psi_j}\bigr)=\bigotimes_{j=1}^n\mathcal L_1(\ket{\psi_j})$.

Fix a spectral point $\phi$ on $\{A,B,C\}$. For any $n$-qubit stabilizer state $\ket s=W\ket0^{\otimes n}$ ($W$ Clifford), each $W^\dagger P_g\ket s$ equals a computational basis state $\ket x$ ($x\in\{0,1\}^n$) up to phase. Applying $W^\dagger$ at $A$ and absorbing phases into a diagonal unitary at $B$ turns $\mathcal L_n(\ket s)$ into $\bigoplus_{x:m_x>0}\ket x_A\otimes\sum_{g\in G_x}\ket g_B\ket g_C$, where the nonempty sets $G_x=\{g:W^\dagger P_g\ket s\in\C\ket x\}$ partition $\{0,1,2\}^n$ and $m_x=|G_x|$. For each $x$ with $m_x>0$, the $k$-th tensor power of $\sum_{g\in G_x}\ket g_B\ket g_C$ has Schmidt rank $m_x^k\le 2^{\lceil k\log_2 m_x\rceil}$, so it is a restriction of $\ket{E_{BC}}^{\otimes\lceil k\log_2 m_x\rceil}$, giving $\phi\bigl(\sum_{g\in G_x}\ket g_B\ket g_C\bigr)\le m_x^{t_A}$ as $k\to\infty$. Since $\sum_x m_x=3^n$, at most $2^n$ terms are nonzero, and $t_A\in[0,1]$, additivity and Jensen's inequality give
\[
\phi(\mathcal L_n(\ket s))\le\sum_{x:m_x>0}m_x^{t_A}
\le 2^{n(1-t_A)}3^{nt_A}.
\]

Now let $\ket\varphi$ be a single-qubit pure non-stabilizer state. The states $P_i\ket\varphi$ ($i=0,1,2$) span distinct lines in $\C^2$ (otherwise $\ket\varphi$ is a Pauli eigenstate), so $\sum_{i=0}^2 c_iP_i\ket\varphi=0$ for some nonzero $c_0,c_1,c_2\in\C$. Applying local linear maps on $A,B$ and then on $B,C$ to $\mathcal L_1(\ket\varphi)=\sum_{i=0}^2(P_i\ket\varphi)_A\ket i_B\ket i_C$ yields
\begin{align*}
\mathcal L_1(\ket\varphi)
&\xrightarrow{\substack{\ket i_B\mapsto c_i\ket i_B\,(i=0,1,2) \\ c_iP_i\ket\varphi\mapsto\ket i_A\,(i=0,1)}}
\ket0_A\ket0_B\ket0_C+\ket1_A\ket1_B\ket1_C-(\ket0_A+\ket1_A)\ket2_B\ket2_C \\[4pt]
&\xrightarrow[\text{on }B,C]{\substack{\ket i\mapsto\ket2+\varepsilon\ket i\,(i=0,1) \\ \ket2\mapsto\ket2}}
\varepsilon\bigl(\underbrace{(\ket0_A\ket0_B+\ket1_A\ket1_B)\ket2_C}_{U}
+\underbrace{(\ket0_A\ket0_C+\ket1_A\ket1_C)\ket2_B}_{V}\bigr)+O(\varepsilon^2).
\end{align*}
Here the $\varepsilon^0$ terms cancel, and $U,V$ have disjoint supports on both $B$ and $C$, with $\phi(U)=\phi(\ket{E_{AB}})=2^{t_C}$ and $\phi(V)=2^{t_B}$. Monotonicity under degenerations gives $\phi(\mathcal L_1(\ket\varphi))\ge\phi(U+V)$. For $t_A>0$, Theorem~\ref{thm:li} and AM--GM yield
\[
\phi(\mathcal L_1(\ket\varphi))^{1/t_A}\ge\phi(U+V)^{1/t_A}\ge 2^{t_C/t_A}+2^{t_B/t_A}\ge 2^{1+(t_B+t_C)/(2t_A)},
\]
so $\phi(\mathcal L_1(\ket\varphi))\ge 2^{t_A+(t_B+t_C)/2}$. For $t_A=0$, projecting $B$ in $U+V$ onto $\operatorname{span}\{\ket0_B,\ket1_B\}$ (annihilating $\ket2_B$) or $\operatorname{span}\{\ket2_B\}$ (annihilating $\ket0_B,\ket1_B$) yields $U$ or $V$, so $\phi(\mathcal L_1(\ket\varphi))\ge\phi(U+V)\ge\max(2^{t_C},2^{t_B})\ge 2^{(t_B+t_C)/2}$.

For $r=\chi\bigl(\bigotimes_{j=1}^n\ket{\psi_j}\bigr)$, applying $\mathcal L_n$ to a minimal stabilizer decomposition gives, as in~\eqref{eq:rank},
\[
2^{n(t_A+(t_B+t_C)/2)}\le r\,2^{n(1-t_A)}3^{nt_A}
\quad\Longrightarrow\quad
\frac{1}{n}\log_2 r\ge a\,t_A+\frac{t_B+t_C}{2}-1.
\]
Taking the maximum over $\phi$ and applying~\eqref{eq:omega-dual} gives $\frac1n\log_2 r\ge\omega_{\C}(a,1/2,1/2)-1$. Since $2a=\log_2(16/9)\in(1/2,1)$, symmetry, homogeneity, and Theorem~\ref{thm:vw} give $\omega_{\C}(a,1/2,1/2)-1=\frac12\omega_{\C}(1,2a,1)-1=a-\frac12+\frac{1}{16a}=0.065626\ldots>1 / {16}$.
\end{proof}

\end{document}